\documentclass[showpacs,twocolumn,prhrenumbers,amsmath,amssymb,floatfix]{revtex4}
\usepackage{amsmath,amsfonts,latexsym,amssymb,graphicx,graphics,epsfig,subfigure,color,makeidx,xcolor,epstopdf,multirow}
\usepackage[colorlinks=true,citecolor=blue,linkcolor=red,anchorcolor=green,urlcolor=cyan]{hyperref}
\usepackage[title]{appendix}
\newcommand{\nn}{\nonumber}

\newcommand {\be}{\begin{equation}}
\newcommand {\ee}{\end{equation}}
\newcommand {\beq}{\begin{eqnarray}}
\newcommand {\eeq}{\end{eqnarray}}

\graphicspath{{plots/}}
\makeatletter

\begin{document}
\title{Quasi-periodic oscillations and photon travel time around a quantum-corrected black hole without Cauchy horizons}

\author{Tao-Tao Sui$^{a}$\footnote{suitaotao@aust.edu.cn}}
\author{Xin-Yang Wang$^{a}$\footnote{wangxy@aust.edu.cn, Corresponding author}}

\affiliation{$^{a}$Center for Fundamental Physics, School of Mechanics and Photoelectric Physics, Anhui University of Science and Technology, Huainan, Anhui 232001,  China \\
}

\begin{abstract}
{We investigate the motion of massive particles around a quantum-corrected black hole without a Cauchy horizon, focusing on how orbital properties depend on the quantum parameter $\zeta$. Increasing $\zeta$ enlarges the event-horizon, photon-sphere, and innermost stable circular orbit (ISCO) radii and raises the ISCO specific energy and angular momentum, whereas the ISCO--photon-sphere separation and the radiative efficiency decrease. These corrections are quantitatively small, so distinguishing this spacetime from its classical counterpart through massive-particle dynamics alone may be challenging. Owing to spherical symmetry, the azimuthal and vertical frequencies coincide, $\Omega_\phi=\Omega_\theta$, and both increase with $\zeta$, while the radial frequency $\Omega_r$ decreases. For a $3:2$ quasi-periodic oscillation (QPO) resonance, $2\nu_U=3\nu_L$, the resonance radius increases with $\zeta$ whereas the upper frequency $\nu_U$ decreases; requiring $\nu_U\geq100\,\mathrm{Hz}$ yields a model-dependent upper bound on the black-hole mass, $M_{\max}\lesssim21.3\,M_{\odot}$, which decreases slightly with $\zeta$. Finally, we assess the influence of the accretion-disk medium on photon propagation from the shadow region to the QPO region. Modeling the transport as a two-dimensional random walk driven by Thomson scattering, with $n_e=10^{22}\,\mathrm{cm}^{-3}$, we find that multiple scattering lengthens the photon travel time by about four orders of magnitude relative to free propagation, producing delays of up to $\sim30\,\mathrm{s}$. Disk-induced scattering should therefore be considered in future high-precision studies of black-hole observations.}
\end{abstract}

\maketitle

\section{Introduction}\label{firstpart}
{General relativity (GR) provides the standard classical description of gravity and has passed stringent tests ranging from Solar-System experiments to observations in the strong-field regime~\cite{Will:2014kxa,GRAVITY:2020gka}. The direct detection of gravitational waves from binary-black-hole mergers~\cite{LIGOScientific:2016aoc,LIGOScientific:2016lio,LIGOScientific:2016sjg,LIGOScientific:2019fpa,LIGOScientific:2025rid} and the horizon-scale images of M87* and Sagittarius~A* obtained by the Event Horizon Telescope~\cite{EventHorizonTelescope:2019dse,EventHorizonTelescope:2019ths,EventHorizonTelescope:2022xnr,EventHorizonTelescope:2022xqj} provide compelling evidence for astrophysical black holes and enable increasingly precise tests of their exterior geometries. Nevertheless, the singularity theorems imply that classical GR generically predicts geodesic incompleteness under physically reasonable conditions~\cite{Penrose:1964wq,Hawking:1970zqf}. Together with the black-hole information problem, this limitation strongly suggests that the classical theory must be supplemented by quantum-gravity effects in the high-curvature regime.}

{Loop quantum gravity (LQG) is a nonperturbative approach in which the geometry of spacetime is quantized~\cite{Rovelli:1997yv,Perez:2012wv}. LQG-inspired effective models have replaced the big-bang singularity with a quantum bounce and have motivated analogous constructions for black-hole interiors~\cite{Ashtekar:2003hd,Ashtekar:2006wn,Ashtekar:2005qt,Gambini:2020nsf}. A central difficulty, however, is to incorporate such quantum corrections in an effective Hamiltonian description while maintaining spacetime covariance. Recently, a generally covariant family of quantum-corrected black-hole solutions was derived by imposing diffeomorphism invariance at the effective level~\cite{Zhang:2024khj,Zhang:2024ney}. The solution considered here has no Cauchy horizon and may therefore evade the mass-inflation instability associated with inner horizons~\cite{Zhang:2024ney}. Its departure from the Schwarzschild geometry is governed by the quantum parameter $\zeta$, making its exterior spacetime a useful setting in which to search for observable signatures of effective quantum gravity.}

{Electromagnetic observations of black holes probe the geometry through the motion and radiation of matter in the strong-field region. Circular geodesics determine the specific energy and angular momentum of disk material, the location of the innermost stable circular orbit (ISCO), and the maximum radiative efficiency~\cite{Bardeen:1972fi,Pugliese:2013zma,Shaikh:2019jfr,Zhang:2017nhl,Zhang:2021xhp,Yang:2021chw,Tan:2024hzw,Yang:2020jno}. The photon sphere, by contrast, controls the critical null trajectories associated with the black-hole shadow ~\cite{Fu:2022yrs,hennigar2018,Gao:2023mjb,Joshi:2020tlq}. In a geometrically thin, optically thick disk, the exterior geometry also fixes the relativistic energy flux and effective-temperature profile through the Novikov--Thorne formalism~\cite{Page:1974he,Thorne:1974ve}. These observables therefore provide complementary probes of the same gravitational field: the shadow is primarily sensitive to null motion near the photon sphere, whereas disk emission and orbital variability probe timelike motion from the ISCO to larger radii.}

{Quasi-periodic oscillations (QPOs) observed in the X-ray flux of black hole binaries provide a direct probe of the characteristic time scales governing the dynamics of the inner accretion flow~\cite{Remillard:2006fc}. Astronomical QPOs are commonly classified into high-frequency (HF, $0.1$--$1$ kHz) and low-frequency (LF, $<0.1$ kHz) regimes~\cite{Stella:1999sj}. In several black hole binaries, HF QPOs appear as twin peaks, with the corresponding frequencies exhibiting a ratio close to $\nu_U/\nu_L=3:2$~\cite{Kluzniak:2001ar,Abramowicz:2002xc,Abramowicz:2004rr}. Although the physical origin of QPOs remains an open question, several widely adopted phenomenological models relate the observed upper and lower frequencies to different combinations of the Keplerian and epicyclic frequencies. These include the relativistic-precession (RP), epicyclic-resonance (ER), warped-disk (WD), and tidal-disruption (TD) models~\cite{Stella:1999sj,Stuchlk:2016,Kato:2004vs,Kato:2008sr,Cadez:2008iv,Kostic:2009hp}. More detailed discussions of these models can be found in Refs.~\cite{Kotrlova:2014ana,Kolos:2020ykz}. Therefore, the relevant properties of HF QPOs have been extensively employed to constrain compact object parameters across various black hole models.~\cite{Chen:2021jgj,Jiang:2021ajk,Liu:2023vfh,Riaz:2023yde,Rayimbaev:2023bjs,Sui:2026fjt,Jumaniyozov:2024eah,Guo:2025zca,Zhang:2025acq,Sui:2025yem,Shahzadi:2023act}.}
 
Black hole shadows and QPOs are usually studied as independent probes of strong-field gravity. Here, we relate their characteristic length and time scales by estimating the photon propagation time from the photon-sphere region, which sets the characteristic scale of the shadow, to the radius of the $3\!:\!2$ QPO resonance. Unstable null geodesics near the photon sphere govern the main features of strong-field lensing and black hole images~\cite{Gralla:2019xty}, motivating us to adopt this region as the starting point of the propagation process. In addition to free propagation determined solely by the spacetime geometry, photons traversing an optically thick accretion disk may undergo repeated scatterings. In a random-walk description, the corresponding diffusion timescale depends on both the propagation distance and the photon mean free path~\cite{Mitalas:1992ApJ}. High-density reflection calculations further indicate that the disk plasma can significantly affect the reprocessed radiation~\cite{Ding:2024vuy}. We therefore compare the free-propagation time with an estimate based on a prescribed scattering model. We emphasize that this estimate characterizes the transport timescale within the adopted model rather than an observable reverberation lag, which additionally depends on the disk response and photon propagation to the observer~\cite{Uttley:2014zca}.

Motivated by these considerations, we investigate the orbital dynamics, QPO properties, and photon-propagation timescales around a quantum-corrected black hole. We first analyze equatorial circular geodesics and examine the effects of the quantum parameter $\zeta$ on the event horizon, photon sphere, ISCO, and radiative efficiency. We then derive the Keplerian, radial epicyclic, and vertical epicyclic frequencies and apply them to four representative twin-peak HF QPO models. Imposing the resonance condition $2\nu_U=3\nu_L$, we determine the corresponding resonance radii, QPO frequency ranges, and associated upper bounds on the black hole mass. We subsequently study photon propagation between the photon-sphere and QPO regions, considering both free propagation in the quantum-corrected spacetime and diffusive propagation through a geometrically thin, optically thick accretion disk.

The remainder of the paper is organized as follows. Section~\ref{secondpart} discusses the motion of massive test particles and the properties of circular orbits around the quantum-corrected black hole. Section~\ref{thirdpart} derives the fundamental frequencies, analyzes the twin-peak high-frequency QPO models, and evaluates the free photon-propagation time between the photon sphere and the QPO resonance region. Section~\ref{timepart} introduces the relativistic thin-disk model and estimates the photon-diffusion time. Finally, Sec.~\ref{conclusion} summarizes our conclusions and discusses the limitations of the present treatment.

\section{The Motion Characteristics of Test Particles Around QC Black Holes}\label{secondpart}

\begin{figure}[htp!]
\includegraphics[width=0.3\textwidth]{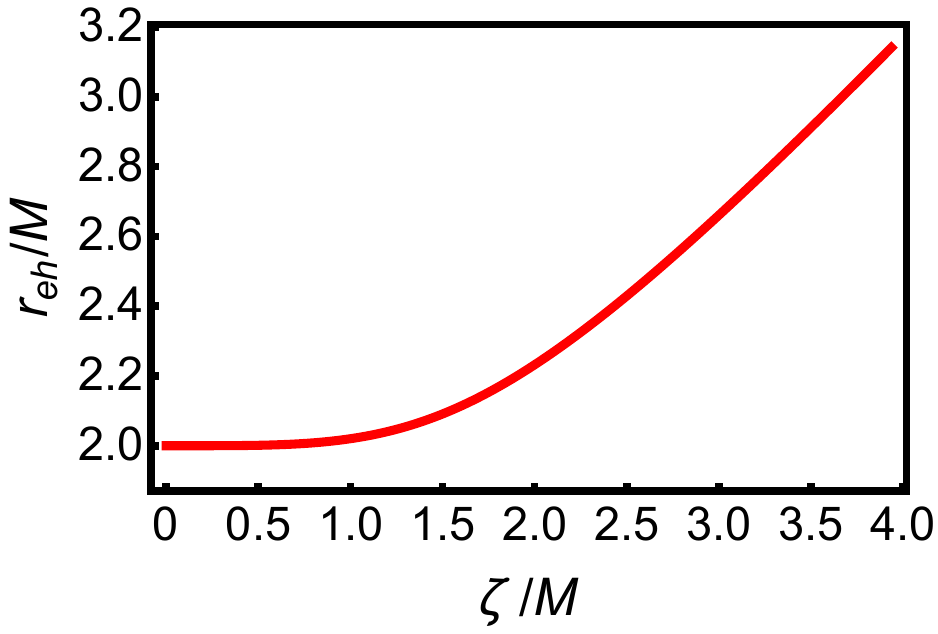}
\caption{The event horizon of the QC black hole with different quantum parameter $\zeta$.}\label{event horizon}
\end{figure}

In Refs.~\cite{Zhang:2024khj,Zhang:2024ney}, the authors formulated an effective Hamiltonian constraint $H_{\rm eff}$, in which the gravitational theories preserve diffeomorphism invariance without requiring any gauge choice. By fixing the free functions that encode quantum gravity corrections, this framework yields a novel class of solutions devoid of Cauchy horizons, a feature that may improve stability against perturbations. The line element of the corresponding QCBH is ~\cite{Zhang:2024ney}
\begin{equation}
ds^{2} =-f(r)dt^{2} +g(r)\mu(r){dr}^{2}+r^2\big(d\theta^{2} +\sin^2{\theta}d\phi^{2}\big),\label{line_element}
\end{equation}
where
\begin{equation}
 \begin{split}
f(r) &= 1 - (-1)^{n}\frac{r^{2}}{\zeta^{2}}\arcsin\left(\frac{2M\zeta^{2}}{r^{3}}\right) - \frac{n\pi r^{2}}{\zeta^{2}},\\
 g(r)&=f(r)^{-1},~~\mu(r)= \big(1-\frac{4M^2\zeta^4}{r^6}\big)^{-1}.
 \end{split}\label{metric_function}
\end{equation}
Here, $\zeta$ denotes the quantum parameter, $M$ represents the black hole mass, and $n$ is an arbitrary integer. In this paper, we will restrict our analysis to asymptotically flat geometries by setting $n=0$. To ensure a regular black hole configuration, the quantum parameter $\zeta$ must satisfy the constraint $\zeta < \sqrt{\pi^3/2} M$. As illustrated in Fig.~\ref{event horizon}, the corresponding event horizon radius $r_{\text{h}}$ increases with $\zeta$.

\begin{figure}[htbp!]
\centering 
\includegraphics[width=0.3\textwidth]{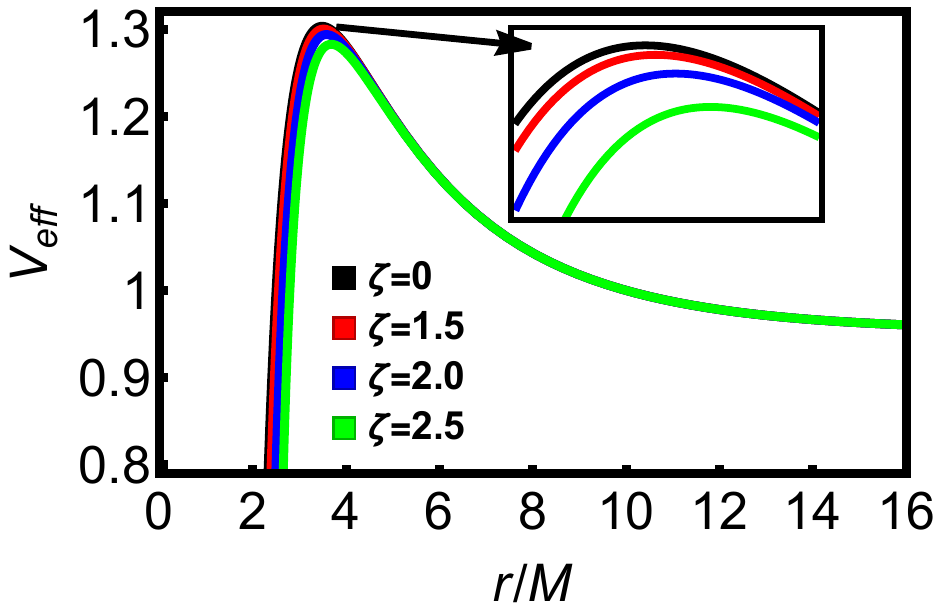}
\caption{Effective potentials $V_{\text{eff}}$ for the radial motion of test particles with angular momentum $\mathcal{L}=4M$, shown for different values of the quantum parameter $\zeta$.}\label{effpotential}
\end{figure}

For this stationary black hole, the Killing vectors $\partial_t$ and $\partial_\phi$ result the conserved total energy $\mathcal{E}$ and the angular momentum $\mathcal{L}$ as
\begin{equation}
\mathcal{E}=-g_{tt}\dot{t},~~\mathcal{L}=g_{\phi\phi}\dot{\phi},
\end{equation}
where $\dot{x}^\mu=dx^\mu/d\lambda$ is the four-velocity of a test particle and the parameter $\lambda$ is the affine parameter. With the normalization condition $g_{\mu\nu}\dot{x}^\mu\dot{x}^\nu=-1$, the equations governing the four-velocity can be rewritten as 
\begin{align}\label{eomall}
&g_{rr}\dot{r}^2+g_{\theta\theta}\dot{\theta}^2=-1-\frac{\mathcal{E}^2}{g_{tt}}-\frac{\mathcal{L}^2}{g_{\phi\phi}}=V_{\text{all}},\nn\\
&V_{\text{all}}=-1+\frac{\mathcal{E}^2}{f(r)}-\frac{\mathcal{L}^2}{r^2\sin^2(\theta)}.
\end{align}
For the equatorial motion, i.e., $\theta=\pi/2$ and $\dot{\theta}=0$, the radial equation of motion becomes
\begin{eqnarray} \label{eomr}
&&\dot{r}^2=\mu(r)^{-1}\big(\mathcal{E}^2-V_{\text{eff}}\big),~V_{\text{eff}}=f(r)\Big(1+\frac{\mathcal{L}^2}{r^2}\Big),
\end{eqnarray} 
where $V_{\text{eff}}$ is the effective potential for radial motion, and the influences of quantum parameter $\zeta$ are illustrated in Fig.~\ref{effpotential}. The result shows that, although the effective potential $V_{\text{eff}}$ decrease with $\zeta$, the decreasing trend is not very obvious, which means that $\zeta$ has a comparatively weak effect on the kinematics of particle motion, as examined further below.

\begin{figure}[htp!]
\includegraphics[width=0.23\textwidth]{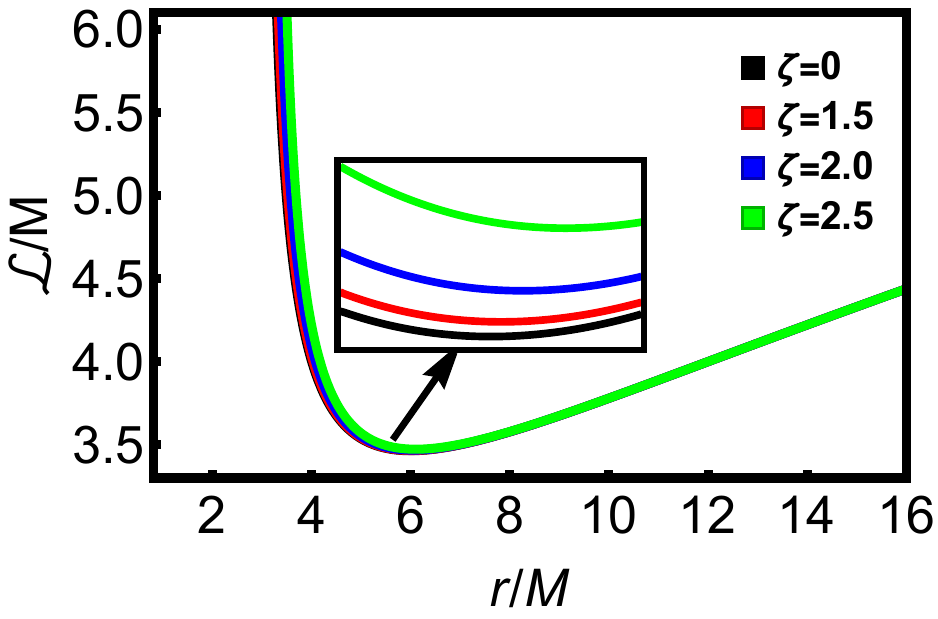}
\includegraphics[width=0.23\textwidth]{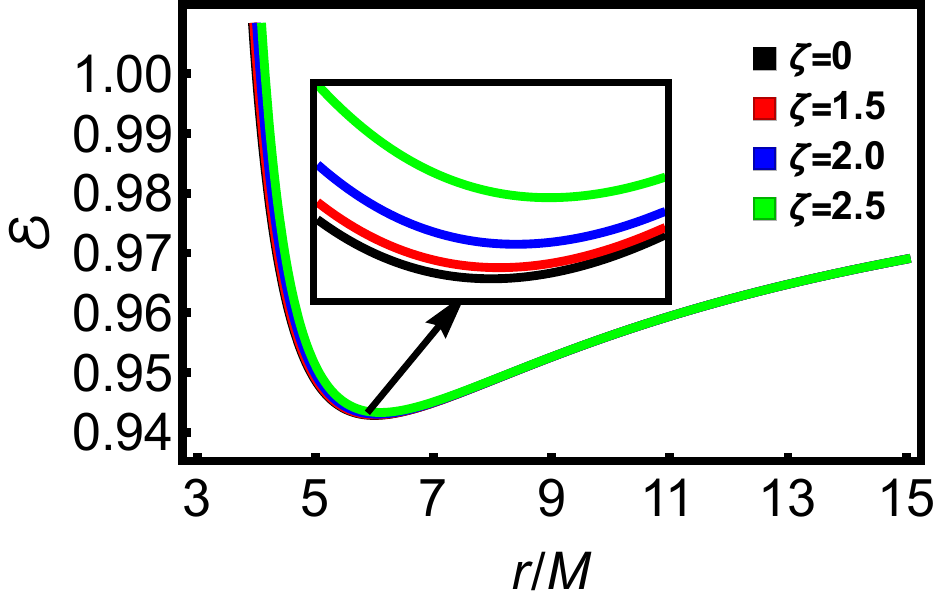}
\caption{The influence of the quantum parameter $\zeta$ on the angular momentum $\mathcal{L}$ and total energy $\mathcal{E}$ of test particles in circular orbits around the QC black hole.}
\label{circularel}
\end{figure}

The conditions for a massive test particle to execute a circular orbit around the QC black hole require $\dot{r}=0$ and $\ddot{r}=0$, or equivalently, $(V_{\text{eff}}=\mathcal{E}^2, \quad \partial_{r}V_{\text{eff}}=0)$, which will yield the angular momentum $\mathcal{L}$ and total energy $\mathcal{E}$ in the form
\begin{align}
\mathcal{L}=\sqrt{\frac{r^3\partial_r f(r)}{2f(r)-r\partial_rf(r)}}, ~
\mathcal{E}=\sqrt{\frac{2f^2(r)}{2f(r)-r\partial_rf(r)}}.
\end{align}
Figure~\ref{circularel} shows the radial profiles of the total energy $\mathcal{E}$ and angular momentum $\mathcal{L}$ for circular geodesics. The result shows that both $\mathcal{E}$ and $\mathcal{L}$ increase with the parameter $\zeta$. Furthermore, increasing $\zeta$ shifts the minima of the energy and angular momentum profiles toward larger orbital radii, while simultaneously increasing the values of these minima. Because these minima identify the innermost stable circular orbit (ISCO), this behavior indicates that the ISCO radius increases with $\zeta$.

\begin{figure}[htbp!]
\includegraphics[width=0.23\textwidth]{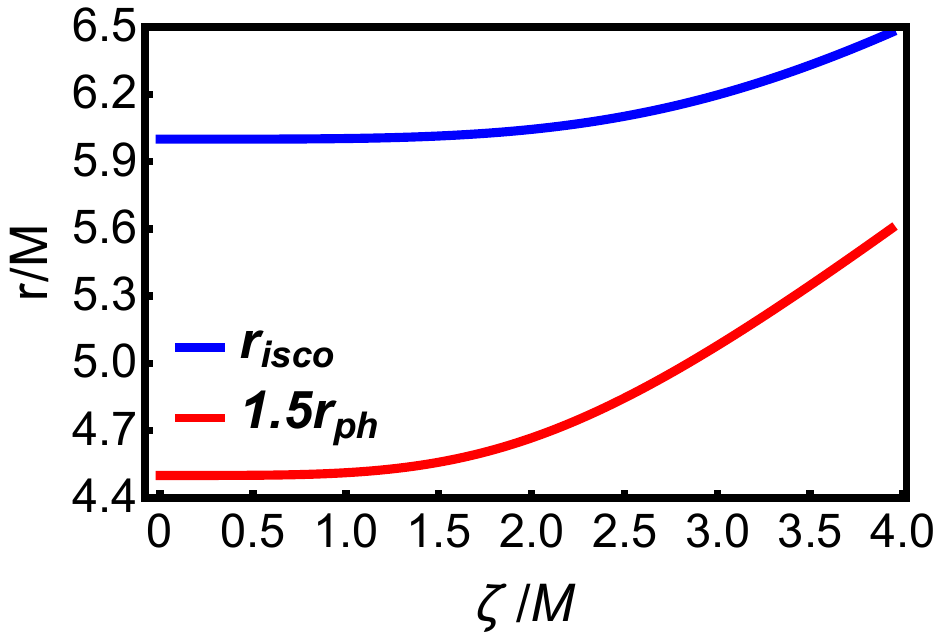}
\includegraphics[width=0.23\textwidth]{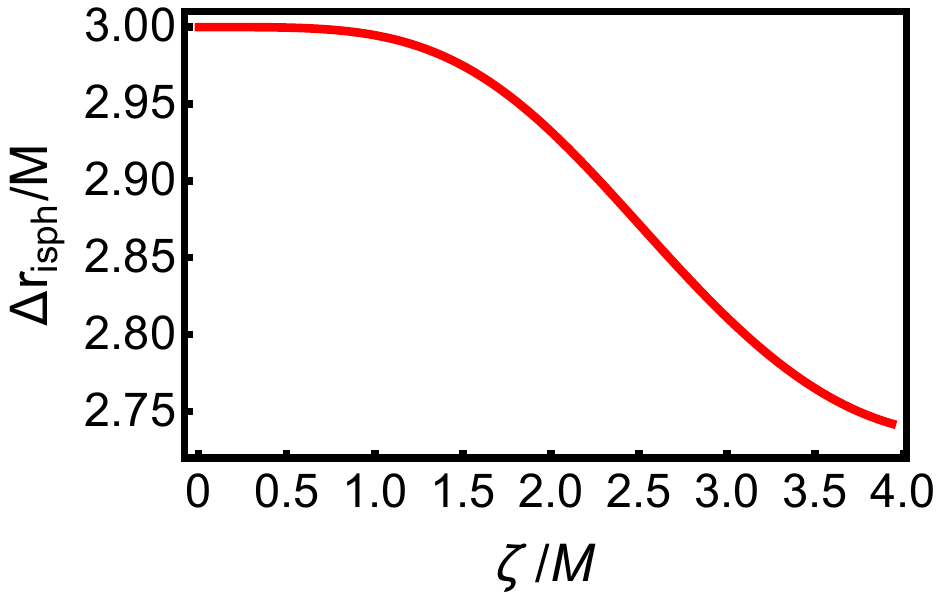}
\caption{The ISCO radius $r_{\text{isco}}$, the photon-sphere radius $r_{\text{ph}}$, and the interval between them $\Delta r_{\text{isph}}=r_{\text{isco}}-r_{\text{ph}}$ around the QC black hole, with different values of the quantum parameter $\zeta$.}\label{iscor}
\end{figure}

\begin{figure}[htp]
\includegraphics[width=0.23\textwidth]{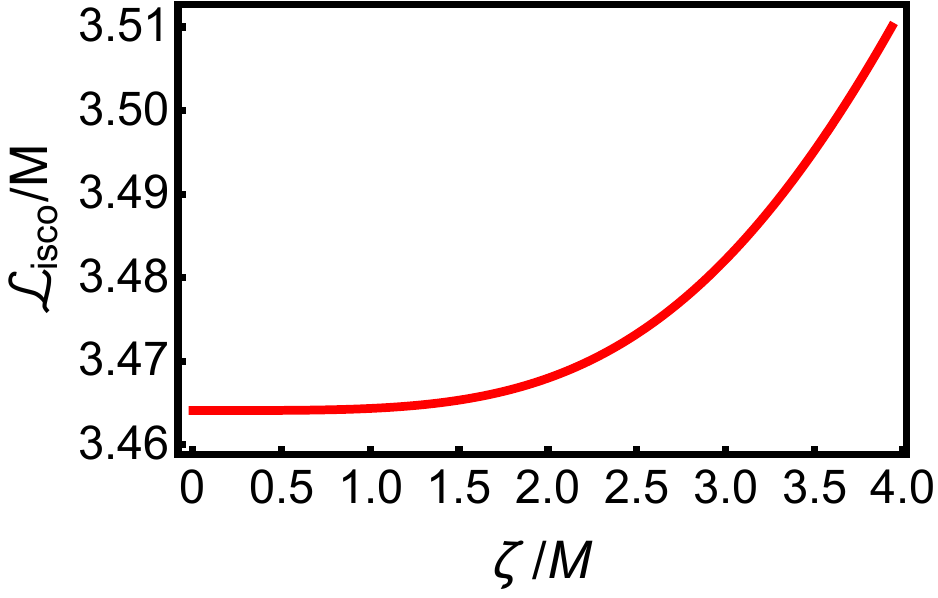}
\includegraphics[width=0.23\textwidth]{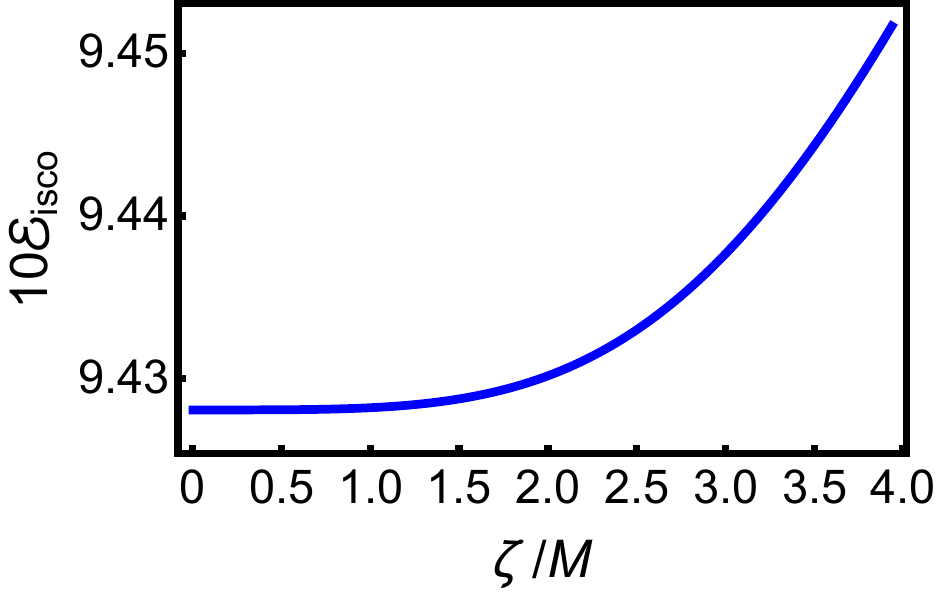}
\caption{The variation of the angular momentum $\mathcal{L}_{ISCO}$ and total energy $\mathcal{E}_{ISCO}$ at the ISCO with respect to the quantum parameter $\zeta$.}
\label{iscole}
\end{figure}

By imposing the stability condition for circular orbits, $\partial_r^2 V_{\text{eff}}\geq0$, i.e., 
\begin{equation}
r f(r)\partial^2_rf(r)-2 r (\partial_rf(r))^2+3f(r)\partial_rf(r)\geq0,\label{iscocondition}
\end{equation}
we can evaluate the dependence of the ISCO radius $r_{\text{isco}}$ on the quantum parameter $\zeta$, as depicted in Fig.~\ref{iscor}. The results show that both $r_{\text{isco}}$ and the photon sphere radius $r_{\text{ph}}$ increase monotonically with $\zeta$, whereas the separation between $r_{\text{isco}}$ and $r_{\text{ph}}$ decreases with $\zeta$. Furthermore, Fig.~\ref{iscole} demonstrates that the corresponding angular momentum $\mathcal{L}_{\text{ISCO}}$ and total energy $\mathcal{E}_{\text{ISCO}}$ at the ISCO both increase with $\zeta$, consistently with the behavior displayed in Fig.~\ref{circularel}.

\begin{figure}[htbp!]
{\includegraphics[width=0.35\textwidth]{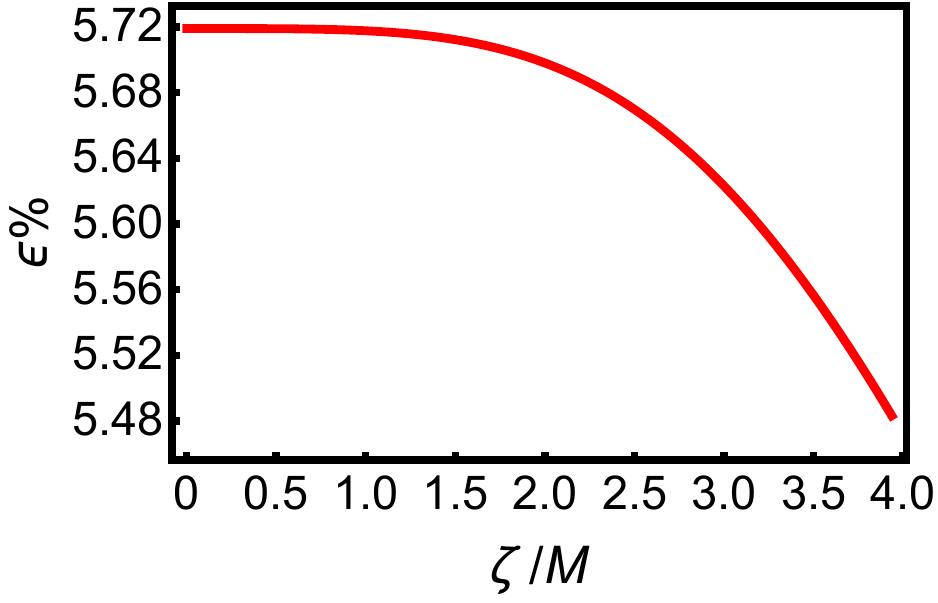}}
\caption{Radiative efficiency $\epsilon $ as a function of the quantum parameter $\zeta$.}\label{iscoeff} 
\end{figure}

For a test particle of unit rest mass, the maximum radiative efficiency $\epsilon$ is \cite{Collodel:2021gxu,Wu:2024sng,Kurmanov:2024hpn,Liu:2024brf}
\begin{equation}
\epsilon = 1 - \mathcal{E}_{\text{ISCO}}.
\end{equation}
The dependence of the radiative efficiency $\epsilon$ on the quantum parameter $\zeta$ is delineated in Fig.~\ref{iscoeff}. It is clear that the radiative efficiency $\epsilon$ decreases with $\zeta$ and reaches a minimum of approximately $5.48\%$.

\section{The Properties of Fundamental frequencies and Quasi-Periodic Oscillations}\label{thirdpart}
For a massive particle orbiting a black hole has three fundamental frequencies associated with motion in the $r,\theta$, and $\phi$ directions. In this section, we will investigate the fundamental frequencies of test particles around a QC black hole, focusing on the effect of quantum parameter $\zeta$ on the Keplerian orbital frequency and on the radial and vertical epicyclic frequencies that characterize perturbations about stable circular orbits. For observers at infinity, the corresponding physical frequencies are $\nu_{i}=\frac{1}{2\pi}\frac{c^3}{G M}\Omega_{i}, (i=r,\phi,\theta)$ in the physical units (Hz).

For the angular direction $\phi$, the angular velocity measured by an asymptotic observer defines the orbital (Keplerian) frequency, $\Omega_\phi = \dot{\phi}/\dot{t}$. In the equatorial plane, $\Omega_\phi$ reduces to
\begin{equation}
\Omega_\phi^2=\partial_rf(r)/2r.
\end{equation}

In the radial and latitudinal directions, small perturbations in $r$ and $\theta$ ($r \to r_0 + \delta r$, $\theta \to \pi/2 + \delta\theta$), generate harmonic epicyclic oscillations about the mini- mum of the effective potential $V_{\text{eff}}$. By imposing the circular motion conditions, $V_{\text{all}}(r_0,\pi/2)=0$ and $\partial_{r,\theta} V_{\text{all}}=0$, we can obtain the radial and vertical epicyclic frequencies measured by a distant observer: 
\begin{eqnarray}
\frac{d^2\delta \theta}{dt^2}+\Omega_\theta^2\delta \theta=0,~~\frac{d^2\delta r}{dt^2}+\Omega_r^2\delta r=0,\label{harmoniceq}
\end{eqnarray}
where 
\begin{eqnarray}
&&\Omega_\theta^2=-\frac{1}{2g_{\theta\theta}\dot{t}^2}\partial^2_{\theta}V_{\text{all}}|_{\theta=\frac{\pi}{2}},\label{hoscillatot}\\
&&\Omega_r^2=-\frac{1}{2g_{rr}\dot{t}^2}\partial^2_{r}V_{\text{all}}|_{\theta=\frac{\pi}{2}},\label{hoscillator}
\end{eqnarray}
which can be reduced to
\begin{eqnarray}
\Omega_\theta^2&=&\partial_rf(r)/2r=\Omega_\phi^2,\label{oscillatot}\\
\mu(r)\Omega_r^2&=&\frac{1}{2}f(r)\Big(\frac{3\partial_rf(r)}{r}+\partial^2_rf(r)\Big)-\big(\partial_rf(r)\big)^2.\label{oscillator}
\end{eqnarray}

\begin{figure}[htbp!]
\subfigure[$\Omega_\phi$]{\label{Kfrequency}
\includegraphics[width=0.23\textwidth]{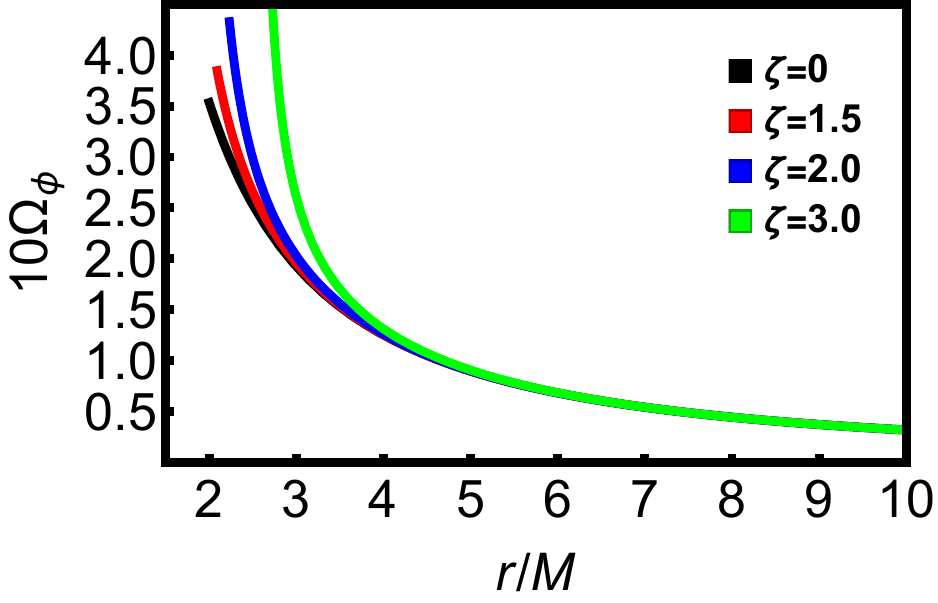}}
\subfigure[$\Omega_r$]{\label{radia oscillation}
\includegraphics[width=0.23\textwidth]{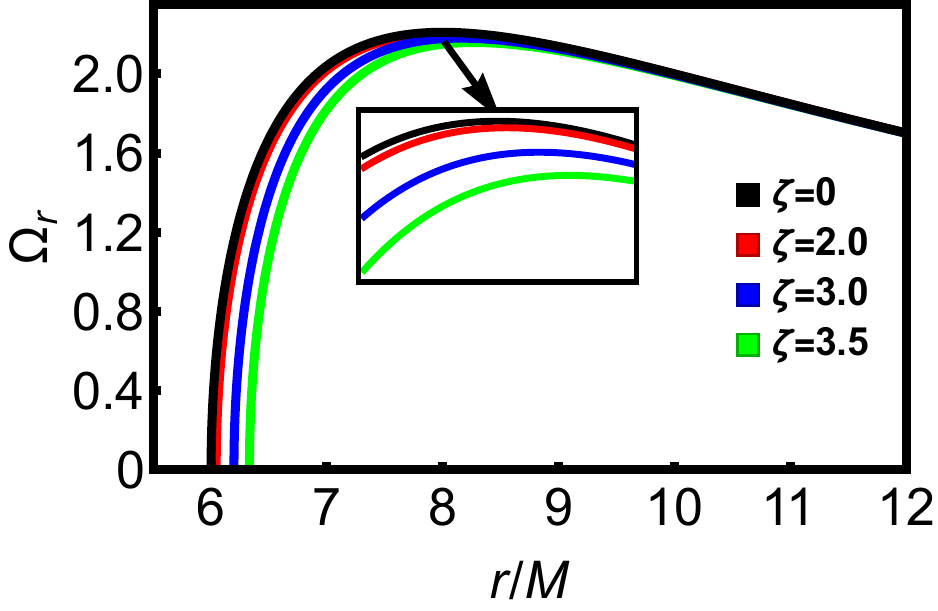}}
\caption{Radial dependence of the Keplerian frequency $\Omega_\phi$ and the radial oscillation frequency $\Omega_r$ of test particles for different values of the quantum parameter $\zeta$.}\label{frequencies}
\end{figure}

For this spherically symmetric QC black hole, the angular and vertical frequencies have the same functional form, yielding $\Omega_{\phi}=\Omega_{\theta}$. The radial profiles of these frequencies for various values of the quantum parameter $\zeta$ are illustrated in Fig.~\ref{Kfrequency}. It is evident that increasing $\zeta$ enhances both $\Omega_{\phi}$ and $\Omega_{\theta}$. Conversely, the behavior of the radial epicyclic frequency $\Omega_{r}$ exhibits a distinct trend under varying $\zeta$, as depicted in Fig.~\ref{radia oscillation}. The numerical results demonstrate that the peak value $\Omega_{r|\text{max}}$ decreases with $\zeta$, while the corresponding localized peak position shifts outward to larger radial coordinates. Furthermore, the variation in the maximum value of $\Omega_{r}$ is relatively insensitive to changes in $\zeta$.

Besides, the geodesic fundamental frequencies are closely related to the observed QPO frequencies in twin-peak HF QPO models, which emphasize the role of the black-hole gravitational field. Consequently, the effect of quantum parameter $\zeta$ on the fundamental frequencies is inherited by the predicted QPO frequencies.  
We therefore examine the influence of the quantum parameter $\zeta$ on twin-peak HF QPOs around a central black hole, considering various QPO models. 

For the twin-peak HF QPO models, we focus on the following four models: (a): The Relativistic Precession (RP) model attributes the observed frequencies to relativistic precession \cite{Stella:1999sj}; (b): The Epicyclic Resonance (ER) model interprets the QPOs as resonances between axisymmetric oscillation modes of a thick accretion disk \cite{Stuchlk:2016,Abramowicz:2001bi}; (c): The Warped Disc (WD) model associates the QPOs with nonaxisymmetric oscillatory modes of a warped thin accretion disk \cite{Kato:2004vs,Kato:2008sr}; (d): The Tidal Disruption (TD) model interprets QPOs signatures of tidally disrupted, large accreting inhomogeneities \cite{Cadez:2008iv,Kostic:2009hp}. Table \ref{table1} lists the upper and lower twin-peak HF QPO frequencies in these models. Further details are available in Refs.~\cite{Kotrlova:2014ana,Kolos:2020ykz}.
\begin{table}[!htb]
\centering
\setlength{\tabcolsep}{6pt}
\renewcommand{\arraystretch}{1.2}
\begin{tabular}{ccccc}
\hline \hline 
\textbf{Model} & \textbf{RP} & \textbf{ER} & \textbf{WD} & \textbf{TD} \\ \hline
$\nu_U$ & $\nu_\phi$  & $\nu_\theta$ & $2\nu_\phi-\nu_r$   & $\nu_\theta+\nu_r$ \\ \hline
$\nu_L$ & $\nu_\phi - \nu_r$ & $\nu_r$ & $2(\nu_\phi-\nu_r)$ & $\nu_\phi$ \\ \hline
\end{tabular}
\caption{The explicit expressions of the upper and lower frequencies for the twin-peak HF QPOs associated with RP, ER, WD and TD models.}\label{table1}
\end{table}

\begin{figure}[!htb]
\subfigure[RP model]{\label{RP model}
\includegraphics[width=0.23\textwidth]{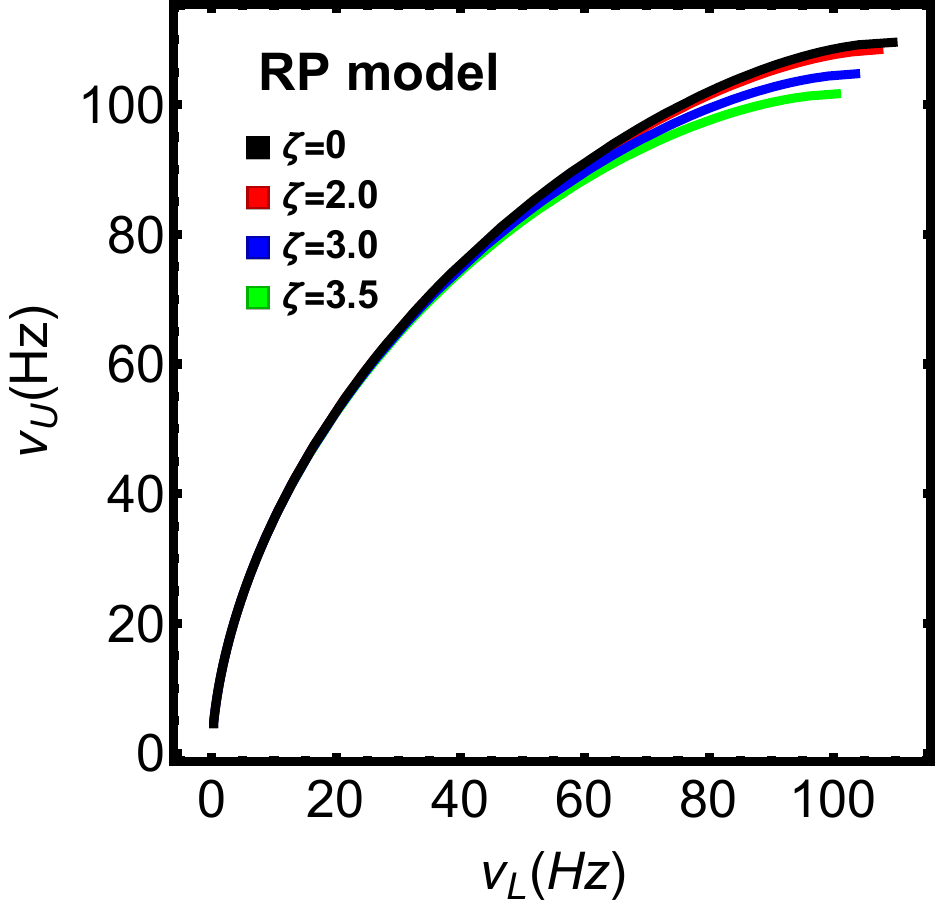}}
\subfigure[ER model]{\label{ER model}
\includegraphics[width=0.23\textwidth]{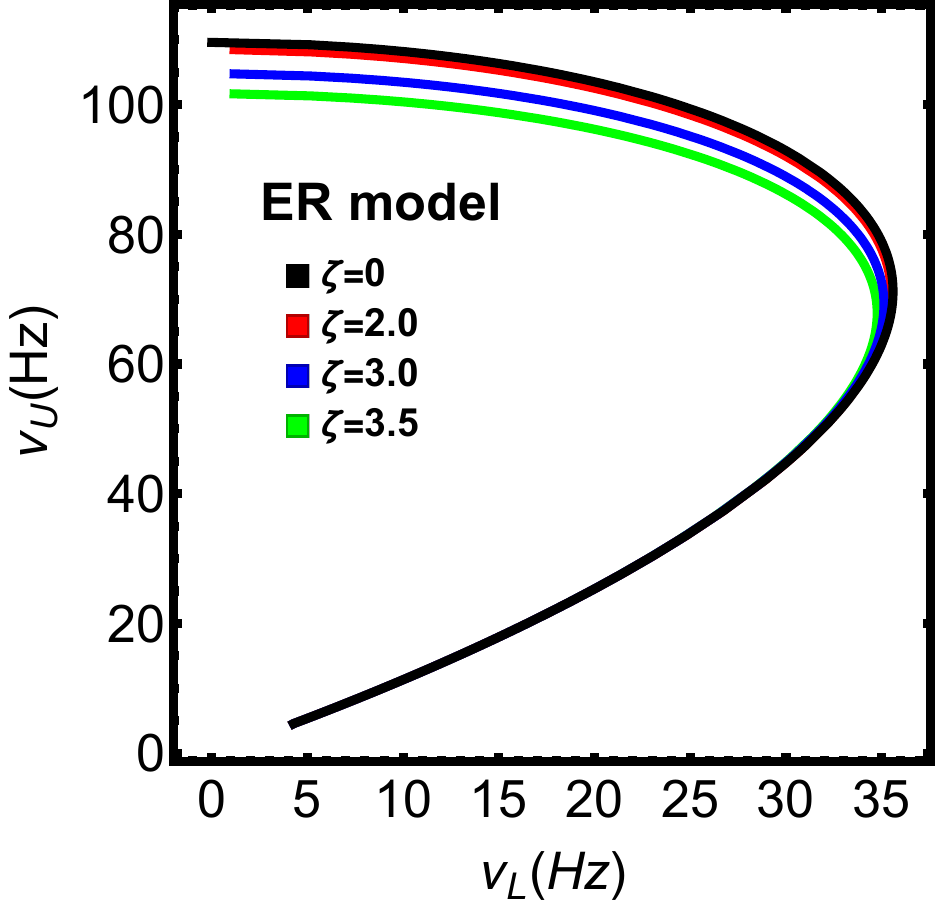}}
\subfigure[TD model]{\label{TD model}
\includegraphics[width=0.23\textwidth]{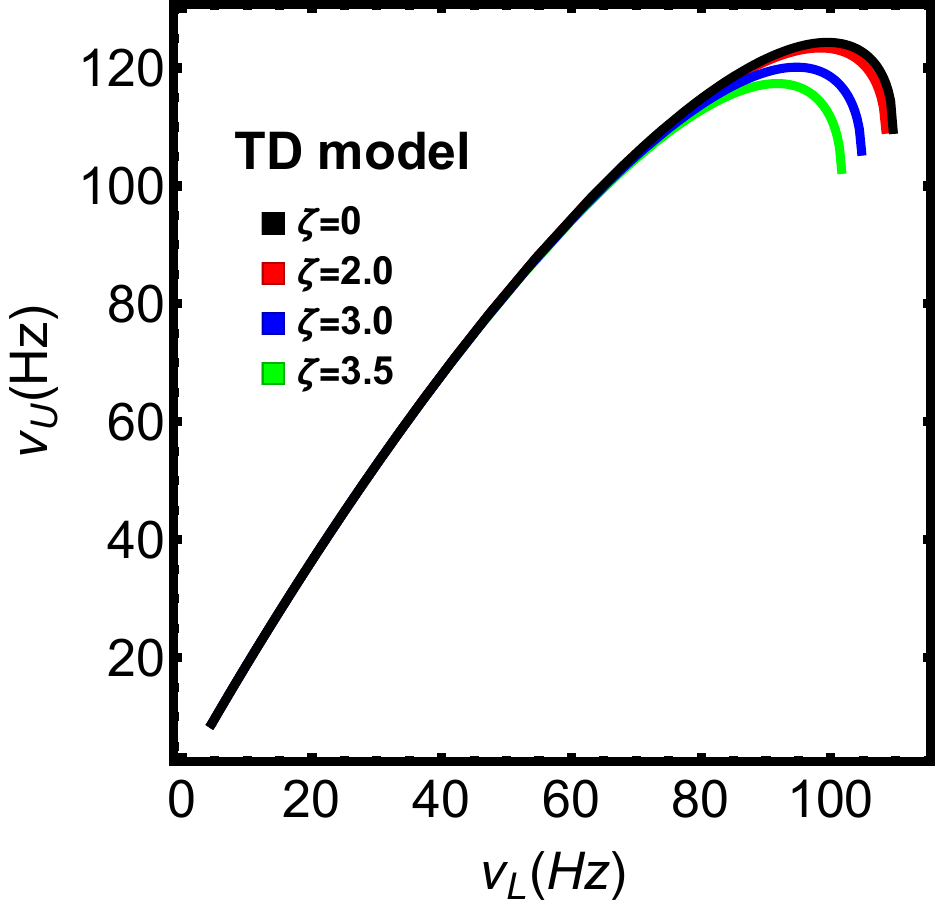}}
\subfigure[WD model]{\label{WD model}
\includegraphics[width=0.23\textwidth]{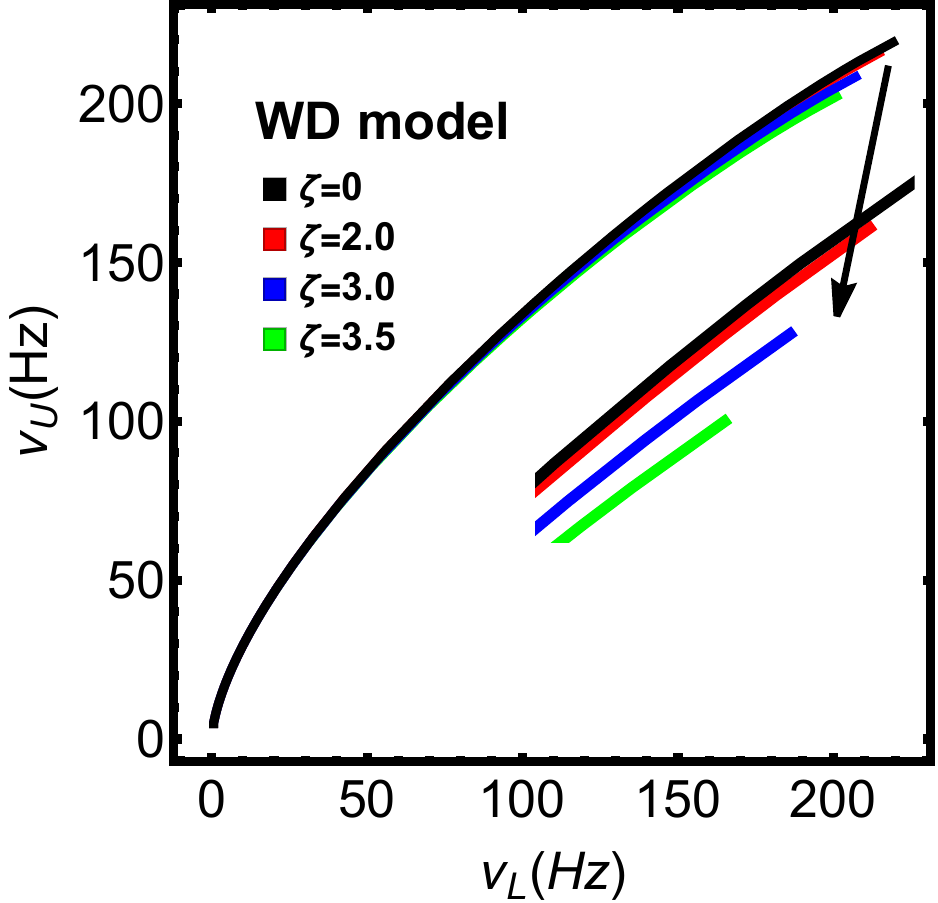}}
\caption{Relations between the upper ($\nu_U$) and lower ($\nu_L$) frequencies of twin-peak HF QPOs in the RP, ER, TD and WD models around QC black hole, shown for various values of the quantum parameter $\zeta$, assuming the black hole mass with $M=20M_\odot$.}\label{oscillation frequency}
\end{figure}

Figure~\ref{oscillation frequency} shows the relation between the upper ($\nu_U$) and lower ($\nu_L$) frequencies of twin-peak HF QPOs, with a black hole mass $M = 20M_\odot$. From Fig. \ref{oscillation frequency}, it is evident that the quantum parameter $\zeta$ suppresses both the upper and lower frequency boundaries in all models, indicating that it reduces the ability of these models to account for the observed twin-peak HF QPOs.

\begin{figure}[!htb]
\subfigure[~Resonance radius $r_{3:2}$]{\label{radii32}
\includegraphics[width=0.23\textwidth]{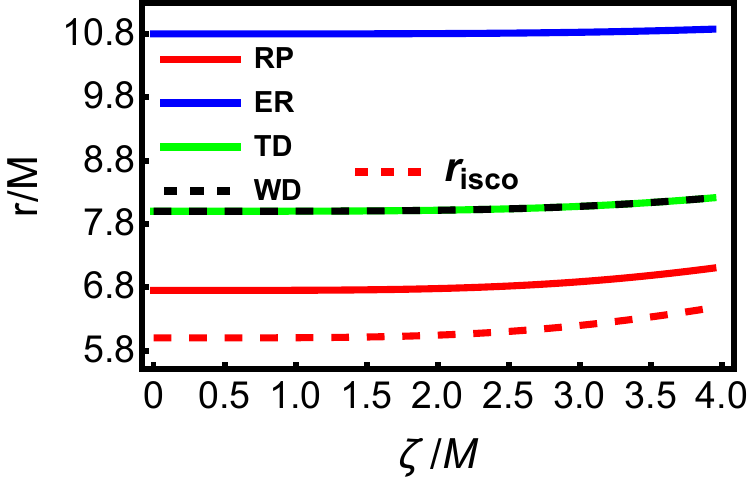}}
\subfigure[~$\nu_U$ at $r_{3:2}$ ]{\label{upper frequency}
\includegraphics[width=0.23\textwidth]{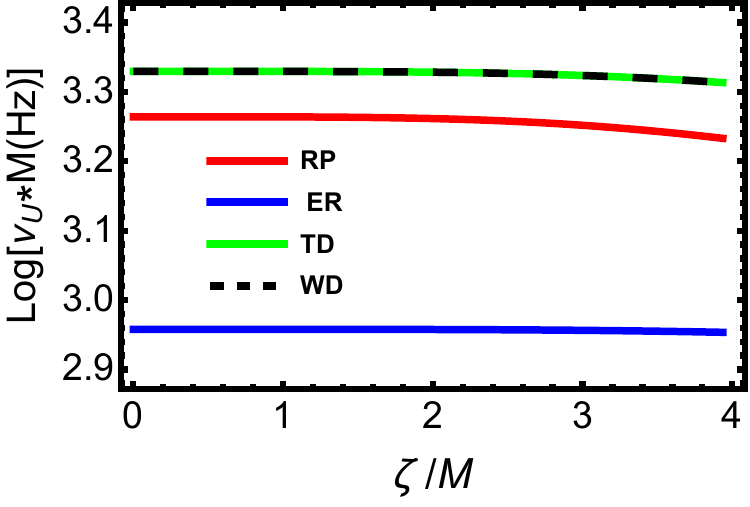}}
\caption{The resonance radius $r_{3:2}$ and the corresponding upper frequency $\nu_U$ for the twin-peak HF QPOs with $2\nu_U=3\nu_L$ are plotted as functions of the quantum parameter $\zeta$ for all QPO models.} \label{radii32up}
\end{figure}

Furthermore, the model proposed by Abramowicz et al, attributes twin-peak HF QPOs to resonances arising in nearly Keplerian accretion disks, implying that the frequency ratios of these QPOs are rational \cite{Abramowicz:2002xc,Abramowicz:2004rr}. This interpretation is supported by the frequent detection with $2\nu_U = 3\nu_L$ in black hole low-mass X-ray binaries and microquasars.
By imposing the resonance condition $2\nu_U = 3\nu_L$, we determine the corresponding resonance radius $r_{3:2}$ and the corresponding upper frequency $\nu_U$ for the twin-peak HF QPOs, as illustrated in Fig. \ref{radii32up}. 

The resonance radii corresponding to the $3:2$ frequency ratio are presented in Fig. \ref{radii32}. It is evident that the WD and TD models predict identical resonance radii under this condition. Among the considered QPO models, the ER model yields the largest resonance radius, while the RP model consistently produces the smallest one, placing the resonance location closest to the ISCO. Despite these quantitative differences, all models exhibit similar dependence on the quantum parameter $\zeta$: the resonance radius $r_{3:2}$ increases monotonically with $\zeta$, although the overall variation remains relatively mild.

Figure \ref{upper frequency} shows the variation of the upper HF QPO frequency $\nu_U$ with the quantum parameter $\zeta$ at the resonance radius $r_{3:2}$. For all considered models, $\nu_U$ decreases as $\zeta$ increases. Under the $3:2$ resonance condition, the TD and WD models provide identical predictions and yield the highest upper frequencies, whereas the ER model gives the lowest values. The predicted upper frequencies of twin-peak HF QPOs cover the range of approximately $\nu_U \sim (898/M-2135/M)$ Hz. By adopting the Tolman–Oppenheimer–Volkoff (TOV) lower mass limit of $3M_{\odot}$ for black holes, this range corresponds to an upper frequency bound of $\nu_U \lesssim 711$ Hz in the QC black hole spacetime.

\begin{figure}[!htb]
\subfigure[~$M_{\text{max}}$]{\label{max mass}
\includegraphics[width=0.23\textwidth]{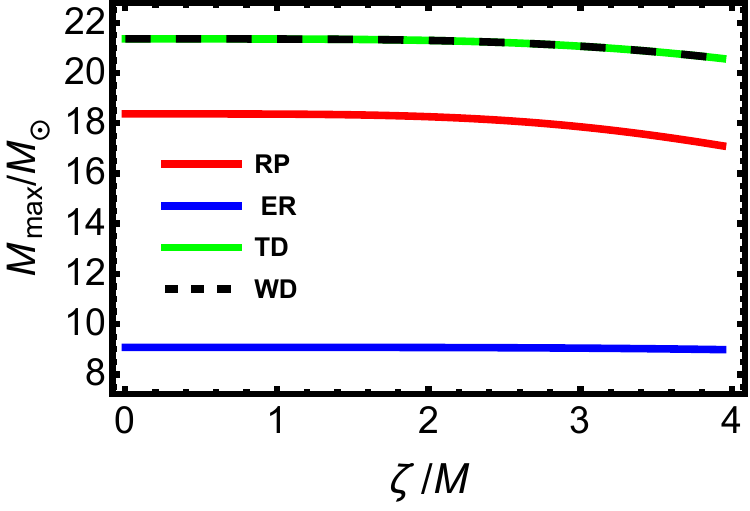}}
\subfigure[~$\Delta t_{g}$]{\label{dtfree}
\includegraphics[width=0.23\textwidth]{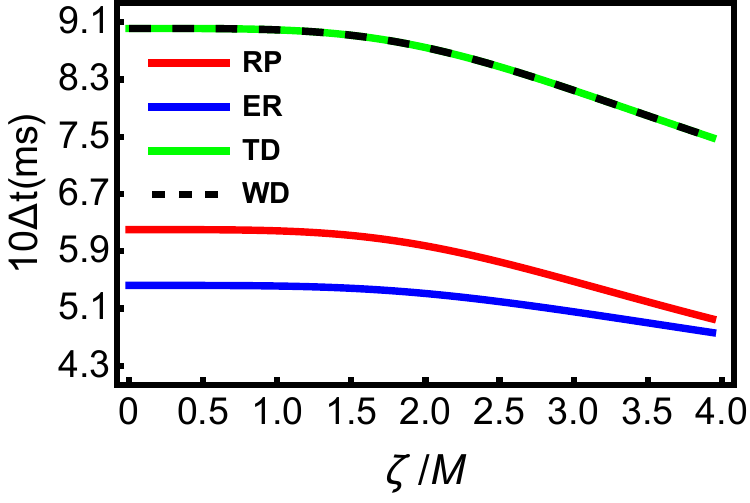}}
\caption{The maximum black-hole mass $M$ compatible with the twin-peak HF
QPOs at the resonant radii $r_{3:2}$ with the limit $\nu_U=100$Hz the corresponding free photon travel time $\Delta t_{g}$ for different QPO models.}\label{max mass time}
\end{figure}

The classification of QPOs into low- and high-frequency components motivates the adoption of $\nu_U=100$ Hz as the approximate lower threshold for HF QPOs. Requiring twin-peak HF QPOs to satisfy $\nu_U\geq100$ Hz, we derive the corresponding upper mass limit for QC black holes, shown in Fig. \ref{max mass}. For all QPO models, the maximum allowed mass $M_{\rm max}$ decreases monotonically with the quantum parameter $\zeta$, although the variation is relatively mild. Overall, within the QC black hole spacetime, the mass of black holes associated with twin-peak HF QPOs is constrained to be below approximately $21.3M_{\odot}$.

Besides, by considering the distance from shadow to QPOs, and the mass of the largest black hole $M_{\text{max}}$, we can get the time $\Delta t_{g}$ it takes for photons to travel freely from shadow to QPOs, where only strong gravitational effects are involved in this process. As shown in Fig. \ref{dtfree}, $\Delta t_{g}$ also decreases with the quantum parameter $\zeta$ for all the QPO modes. In the ER model, both the resonance radius $r_{3:2}$ and the maximum allowed mass $M_{\text{max}}$ depend only weakly on $\zeta$, which can result $\Delta t_{g}$ variations with respect to $\zeta$ are also relatively insensitive. Even in the most extreme case considered, the maximum travel time remains below $1$ms and is negligible at the precision of current astronomical observations.

\section{Time from shadow to QPO in the accretion disk}\label{timepart}\label{qpopart}
Photons in the black hole shadow region, being near unstable photon orbits, will either fall into the black hole or escape to infinity when subjected to minor perturbations. When escaping photons lie in the same plane as the black hole's accretion disk, they interact with the plasma within the disk, resulting in multiple scattering events and energy absorption. The influence of the accretion disk on photon trajectories not only alters the final energy of the photons but also affects their travel time. 

This process can be approximated by the propagation of photons from the center to the edge of the Sun. In Ref.~\cite{Mitalas:1992ApJ}, the authors employed a random walk method to calculate the corresponding photon travel time. Drawing upon the similarity in photon dynamics, we adopt the same approach to compute the time required for photons to travel from the black hole shadow region to the QPO resonance radius.

\subsection{Effective Temperature of the Accretion Disk}
\begin{figure}[!htb]
\subfigure[~$\mathcal{F}(r/M)$]{\label{flux emitted}
\includegraphics[width=0.23\textwidth]{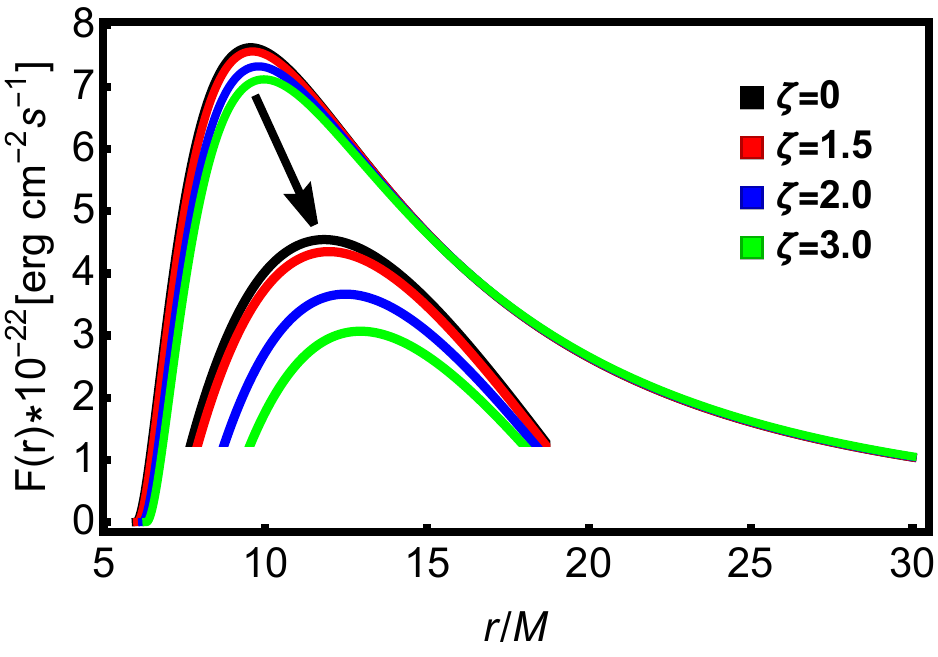}}
\subfigure[~$T(r/M)$ ]{\label{effectiveT}
\includegraphics[width=0.23\textwidth]{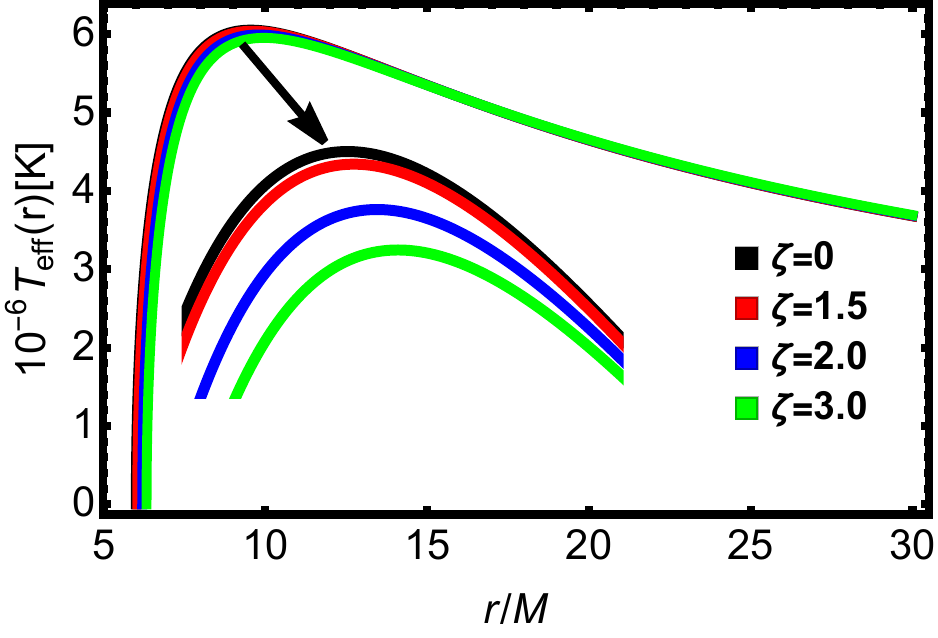}}
\caption{Radial dependence of the energy flux $\mathcal{F}(r/M)$ and temperature profile $T(r/M)$ with different values of quantum correction parameters.}\label{effective ft}
\end{figure}

We adopt the relativistic thin-disk formalism developed by Novikov and Thorne \cite{Thorne:1974ve,Page:1974he} to investigate the properties of accretion disks, which describes a geometrically thin and optically thick accretion disk around a compact object. Within this framework, the accretion flow is assumed to be quasi-steady and sub-Eddington, with the accretion rate satisfying
$\dot{\mathcal{M}}\lesssim (0.03-0.5)\dot{\mathcal{M}}_{\rm Edd}$. Under these assumptions, the radiative flux emitted from the disk surface is given by \cite{Thorne:1974ve,Page:1974he}
\begin{equation}
\mathcal{F}(r) =-\frac{\dot{M}}{4\pi \sqrt{\tilde{g}}(\mathcal{E}-\Omega\mathcal{L})^{2}}\Omega'\int_{r_{isco}}^{r}dr\,(\mathcal{E}-\Omega\mathcal{L})\mathcal{L}',
\end{equation}
where $\dot{M}$ denotes the mass accretion rate, $\mathcal{E}$ and $\mathcal{L}$ represent the specific energy and angular momentum of particles on circular equatorial orbits, respectively, and $\Omega$ is the angular velocity of the disk matter. A prime indicates differentiation with respect to the radial coordinate. and the quantity $\tilde{g}=-g_{tt}g_{rr}g_{\phi\phi}$ is the metric function evaluated in the equatorial plane. The effective disk temperature then follows from the Stefan–Boltzmann law,
\begin{equation}
T(r)=\big(\mathcal{F}(r)/ \sigma_{B}\big)^{1/4},
\end{equation}
where $\sigma_{\rm B}$ is the Stefan--Boltzmann constant. Since $\mathcal{F}(r/M)\propto M^{-1}$ and $T(r/M)\propto M^{-1/4}$, both the flux and temperature decrease with black hole mass $M$. To illustrate their maximum values, we consider the minimum mass allowed by the twin-peak HF QPO constraints shown in Fig.~\ref{max mass}, $M=9M_{\odot}$, and set the accretion rate at $\dot{\mathcal{M}}=0.5\,\dot{\mathcal{M}}_{\rm Edd}$. The resulting profiles of $\mathcal{F}(r/M)$ and $T(r/M)$ for different values of the quantum parameter $\zeta$ are presented in Fig.~\ref{effective ft}.

As shown in Fig.~\ref{effective ft}, both $\mathcal{F}(r/M)$ and $T(r/M)$ decrease monotonically with increasing $\zeta$. The effective temperature of the accretion disk is of order $10^{6}\mathrm{K}$, comparable to the temperature at the center of the Sun. This similarity motivates an order-of-magnitude estimate of the photon diffusion time based on the method used to estimate the diffusion time from the solar interior to its surface \cite{Mitalas:1992ApJ}.

\subsection{The time from shadow to QPO}
{As shown in Ref.~\cite{Mitalas:1992ApJ}, the authors considered the variation of photon mean free path across different layers of the Sun. By integrating Chandrasekhar's random walk theory with three-dimensional scattering processes, they estimated the time required for photons to diffuse from the solar interior to the surface. Motivated by this approach, we estimate the photon diffusion time in the accretion disk.} Since the present analysis is restricted to the radial region associated with QPO production in the equatorial plane, the photon propagation is modeled as a two-dimensional random-walk diffusion process within that plane. Ref.~\cite{Ding:2024vuy} investigated the impact of incorporating high-density corrections into the XILLVER reflection code and showed that the electron density in the accretion disks of stellar-mass black-hole X-ray binaries typically lies in the range $10^{18}\mathrm{cm}^{-3}\lesssim n_e\lesssim10^{22}\mathrm{cm}^{-3}$.

To obtain a conservative upper estimate of the diffusion time between the shadow region and the QPO-emitting regions, we take the upper end of this range as the characteristic electron density throughout the disk. Accordingly, the electron density is assumed to remain spatially uniform during the diffusion process $n_e = 10^{22} \mathrm{cm}^{-3}$ within the radial range extending from the ISCO to the QPO radius. 

As we calculated above, the effective temperature  $T_{eff}$ of the accretion disk can be approximated as the central temperature of the Sun. We therefore use the Thomson scattering cross section to estimate the photon mean free path 
\begin{equation}
\lambda(r)=\frac{1}{\sigma_{\mathrm{T}}~n_{\mathrm{e}(r)}}.
\end{equation} 
The differential number of steps in the two-dimensional random walk is
\begin{equation}\mathrm{d}n = \frac{4\ell \mathrm{d}\ell}{\lambda^2(r)},~~ \text{with} ~~ \ell(r)=\int^{r}_{r_{isco}} \sqrt{g_{rr}(r')} dr'
\end{equation} 
where $\ell(r)$ is the proper radial distance traversed by photons, and the  integral for $\mathrm{dn}$ gives the total number of random steps taken by photons during their propagation. Calculated by dividing the local proper time by the gravitational redshift factor $\mathrm{d}t=\lambda/(c\sqrt{-g_{tt}})~\mathrm{d}n$, and the 
corresponding travel time $\Delta t_{d}$ through the disk is
\begin{equation}
\Delta t_{\mathrm{d}} = \int_{0}^{\Delta \ell} \frac{4\ell}{c\lambda\sqrt{-g_{tt}(\ell)}}\mathrm{d}\ell = \frac{4}{c} \int_{r_{isco}}^{r_{QPO}}\frac{\ell(r)}{\lambda(r)}\sqrt{\frac{g_{rr}}{-g_{{tt}}}} \mathrm{d}r.
\end{equation}
Then, the total travel time $\Delta t_{d}$ for the photons to propagate from the shadow region to the QPO-emitting region is therefore
\begin{equation}
\Delta t_{d}=\frac{1}{c} \int_{r_{ph}}^{r_{isco}}\sqrt{\frac{g_{rr}}{-g_{{tt}}}} \mathrm{d}r+\frac{4}{c} \int_{r_{isco}}^{r_{QPO}}\frac{\ell(r)}{\lambda(r)}\sqrt{\frac{g_{rr}}{-g_{{tt}}}} \mathrm{d}r,
\end{equation}
and the corresponding $\Delta t_{d}$ for four QPO models are shown in Fig. \ref{dtall}. 

From Fig. \ref{dtall}, we can see that the parameter $\zeta$ has a suppressing effect on the photon propagation time $\Delta t_d$ between the shadow and QPO regions. Relative to the free propagation time $\Delta t_g$ of photons (Fig. \ref{dtfree}), the accretion disk increases the photon travel time by approximately four orders of magnitude. In all QPO models, the RP model consistently predicts the shortest travel time $\Delta t_d$, since the corresponding resonance radius $r_{3:2}$ lies close to the ISCO, which is the inner edge of the disk (see Figure \ref{radii32}). This means that during the process of photons spreading from the shadow region to QPO, the effective blocking distance caused by the accretion disk is comparatively short. Additionally, during the random motion of photons within the accretion disk, the total travel time scales approximately as $\Delta t_d \propto M^2 \delta l^2$. After disk interactions are included, the time associated with ER model is no longer the shortest. The time associated with WD (TD) model can be considered similar to that of ER model, and both reach a maximum value of approximately $30$s.

\begin{figure}[!htb]
\subfigure[~$\Delta t_{d}$]{\label{dtall}
\includegraphics[width=0.35\textwidth]{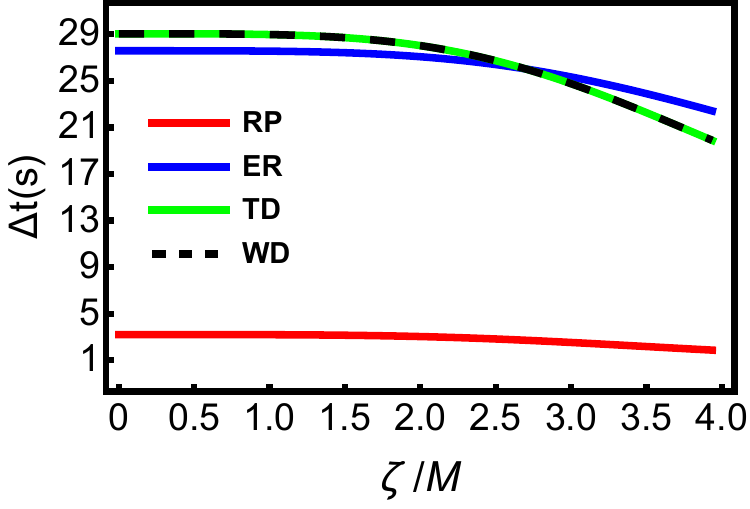}}
\caption{Photon propagation time $\Delta t_d$ from the shadow to QPO regions for the different QPO models}\label{dtall}
\end{figure}

\section{Conclusion and Discussion}\label{conclusion}
We have investigated the motion of test particles, the fundamental orbital frequencies, and twin-peak HF QPOs around a QC black hole without a Cauchy horizon. The quantum parameter $\zeta$ shifts the event horizon, photon sphere, and ISCO to larger radii. It also increases the energy and angular momentum at the ISCO while reducing the maximum radiative efficiency to approximately $5.48\%$ over the parameter range considered. Although the quantum parameter $\zeta$ does influence the kinematic properties of massive particles in the vicinity of QC black holes, the magnitude of this effect is relatively small. This poses a significant challenge for distinguishing QC black holes through observations of particle dynamics. At a fixed orbital radius, the Keplerian and vertical epicyclic frequencies increase with $\zeta$, whereas the maximum radial epicyclic frequency decreases only weakly and moves to a larger radius. 

For the RP, ER, WD, and TD descriptions of twin-peak HF QPOs, the resonance radius $r_{3:2}$ increases with $\zeta$, while the corresponding upper frequency $\nu_U$decreases. The WD and TD models predict the same resonance radius and upper frequency under the resonance condition $(2\nu_U=3\nu_L)$; the RP model places the resonance closest to the ISCO, whereas the ER model places it farthest away. Requiring the upper frequency to satisfy $\nu_U\geq100$ Hz yields a model-dependent maximum black-hole mass $M_{max}$, that decreases mildly with $\zeta$ and remains below approximately $21.3M_{\odot}$. The free photon travel time between the shadow and QPO regions is below $1\,\mathrm{ms}$ in all cases considered.

To estimate the effect of the accretion disk on photon propagation, we calculate the travel time from the black hole shadow region to the QPO region in the disk. We assume Thomson scattering in a medium with a uniform electron density set to the upper bound of the inferred range for stellar-mass black hole accretion disks, and model photon transport as a two-dimensional random walk in the equatorial plane. The RP model yields the shortest delay because its resonance radius lies closest to the ISCO. Compared with free propagation, scattering in the disk increases the photon travel time between regions shadow and QPO regions by approximately four orders of magnitude, with a maximum delay of about $30\mathrm{s}$. Despite this enhancement, such delays are expected to have a negligible impact on current black hole observations. Given the simplifying assumptions, these results should be interpreted as conservative order-of-magnitude estimates rather than complete radiative-transfer predictions. A more realistic treatment would account for radial and vertical density profiles, energy-dependent absorption and scattering, disk inclination and thickness, and photon transport along null geodesics to the observer. 

\begin{acknowledgments}
{This work is supported by the Scientific Research Foundation for High-level Talents of Anhui University of Science and Technology Grant No. (2024yjrc164), and the National Natural Science Foundation of China under Grants No. (12675170) and No. (12635010)}.
\end{acknowledgments}

\end{document}